\documentclass[sigconf]{acmart}

\renewcommand\footnotetextcopyrightpermission[1]{} 
\AtBeginDocument{%
  }

\setcopyright{acmlicensed}
\copyrightyear{2026}
\acmYear{2026}
\acmDOI{XXXXXXX.XXXXXXX}
\acmConference[KDD '26]{ACM SIGKDD Conference on Knowledge Discovery and Data Mining}{August 09--13, 2026}{Jeju, Korea}
\acmISBN{978-1-4503-XXXX-X/26/08}

\usepackage{booktabs}
\usepackage{multirow}
\usepackage{amsmath}
\usepackage{amsfonts}
 
\usepackage{amssymb}
\usepackage{mathtools}
\usepackage{xspace}
\usepackage{url}
\usepackage{amsthm}
\usepackage{makecell}
\usepackage{svg}
\usepackage{comment}
\usepackage{color}
\usepackage{makecell}
\usepackage{afterpage}
\usepackage[table]{xcolor}

\usepackage{algorithm}
\usepackage{algpseudocode}
\usepackage{nicefrac}

\newtheorem{definition}{Definition}
\newtheorem{theorem}{Theorem}

\newcommand{\sysname}{Wenbo\xspace}
\newcommand{\benchname}{ARGB\xspace}

\usepackage{algorithm,algpseudocode}
\begin{document}


\title{Wenbo: Scaling Agent Reasoning via Dynamic DAG Scheduling}

\author{Feiyang Chen}
\email{feiyang73@sjtu.edu.cn}
\affiliation{
  \institution{Shanghai Jiao Tong Univ.}
  \city{Shanghai}
  \country{China}
}

\author{Junqing Yang}
\email{jy5675@nyu.edu.cn}
\affiliation{
  \institution{New York Univ.}
  \city{New York}
  \country{United States}
}

\author{Wentao Zhang}
\email{zhang_wt@sjtu.edu.cn}
\affiliation{
  \institution{Shanghai Jiao Tong Univ.}
  \city{Shanghai}
  \country{China}
}

\author{Zheng Wang}
\email{wzheng@sjtu.edu.cn}
\affiliation{
  \institution{Shanghai Jiao Tong Univ.}
  \city{Shanghai}
  \country{China}
}

\author{Li Pan}
\email{panli@sjtu.edu.cn}
\affiliation{
  \institution{Shanghai Jiao Tong Univ.}
  \city{Shanghai}
  \country{China}
}

\author{Jianhua Li}
\email{lijh888@sjtu.edu.cn}
\affiliation{
  \institution{Shanghai Jiao Tong Univ.}
  \city{Shanghai}
  \country{China}
}

\begin{abstract}
Large-scale LLM agent serving suffers from resource fragmentation because existing systems assign each task a fixed bundle of GPU and CPU resources. We present \textbf{\sysname}, a DAG-centric execution system that builds executable DAGs from agent reasoning graphs and dynamically schedules their computation nodes across shared GPUs and CPUs through a Director, Scheduler, and Workers.
Our theoretical analysis shows that the potential speedup depends on the balance between resource availability and workload demands
\textit{For example, with one GPU and 1,024 CPUs, the potential speedup can reach $\mathbf{1{,}024\times}$.}
We also introduce \textbf{\benchname}, an agent reasoning graph benchmark comprising real-world workloads (\textbf{\benchname-R}) and configurable synthetic workloads (\textbf{\benchname-S}). 
Experiments show that \sysname achieves $2$--$4\times$ higher throughput than the state-of-the-art method Flash-Searcher on real-world workloads, with even much larger gains on synthetic workloads.
Our code is available at \url{https://github.com/wenbo-project/wenbo}.
\end{abstract}


\maketitle

\section{Introduction}

The remarkable reasoning capabilities of large language models (LLMs) have
made LLM-based agents a powerful paradigm for solving complex tasks that
require planning, tool use, memory access, and interaction with external
environments. By combining LLM inference with external tools and control
logic, agent frameworks such as LangChain, AutoGen, and BabyAGI support
applications ranging from code generation to multi-step research assistance
~\cite{chase2022langchain, wu2023autogen, nakajima2023babyagi}.
As these applications evolve toward large-scale services with massive numbers
of concurrent agent tasks, efficiently managing the computation and resources
required by agent reasoning becomes an increasingly important systems
challenge.

However, existing agent systems typically adopt a task-centric execution
model, in which an incoming agent task is assigned a fixed resource bundle,
such as GPU and CPU resources, and retains these resources throughout its
lifetime ~\cite{moritz2018ray}. This model is
ill-suited to large-scale agent workloads because agent execution consists
of heterogeneous computation stages with different resource requirements.
LLM inference is primarily GPU-intensive, whereas tool invocation, retrieval,
data processing, and orchestration often rely on CPUs. These stages alternate
dynamically throughout an agent's execution, leaving some allocated resources
idle while others are actively used. Such coarse-grained resource ownership
causes substantial resource fragmentation and limits cluster-wide utilization.
Consequently, scaling agent services requires an execution model that can
decouple individual computation steps from the resources assigned to an
entire task.

\begin{figure}[!t]
  \centering
  \includegraphics[width=\linewidth]{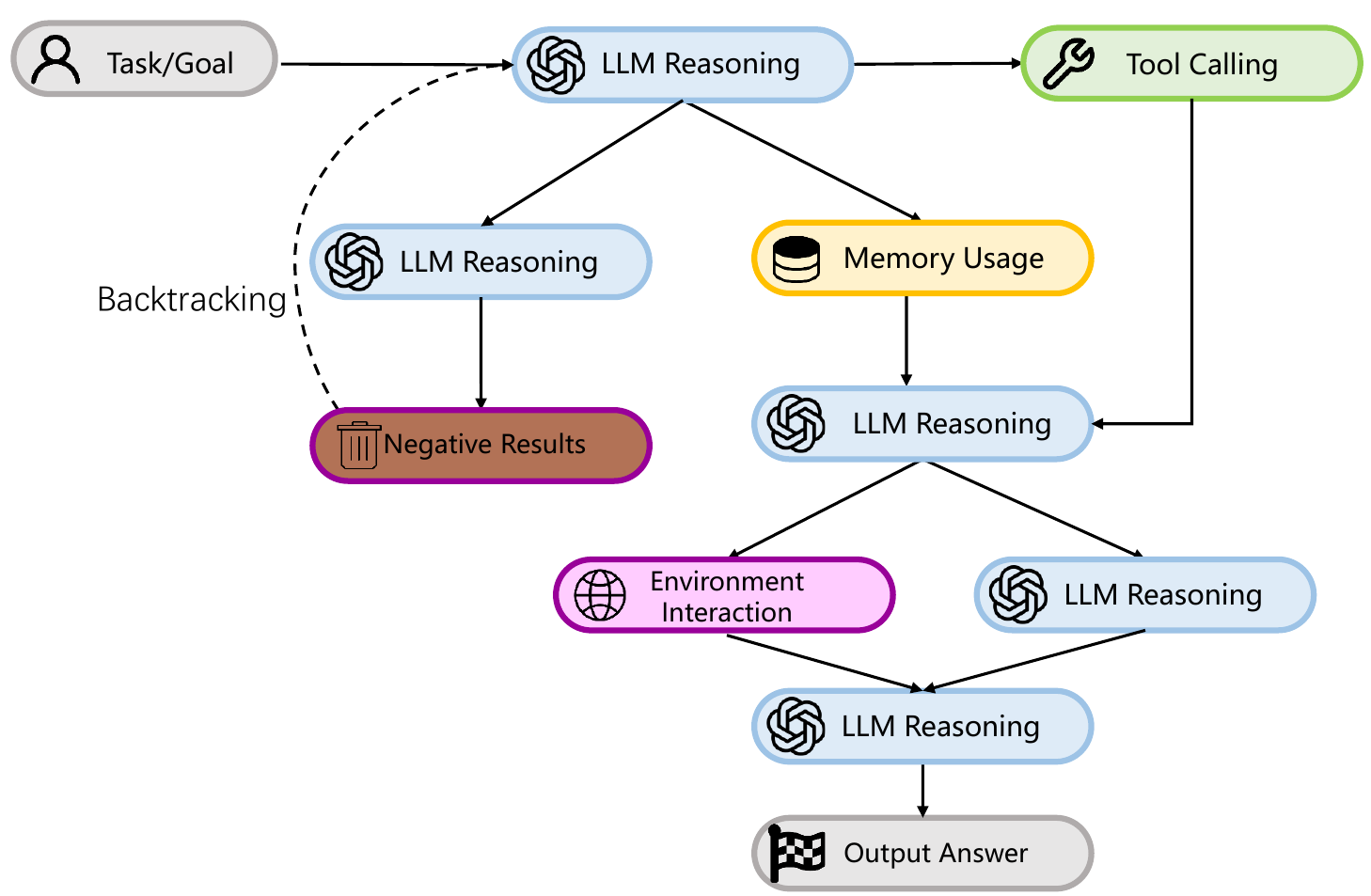}
  \caption{Graph abstraction for LLM agent reasoning.}
  \label{fig:agent_as_graph}
  \Description{1}
\end{figure}

Meanwhile, recent advances in LLM reasoning have demonstrated the
effectiveness of graph-based approaches, exemplified by Graph-of-Thoughts,
which organize reasoning into interconnected thoughts rather than a single
linear chain ~\cite{zhang2026dag}. As shown in Figure~\ref{fig:agent_as_graph}, an agent reasoning process can also be naturally represented as a reasoning graph, where each node corresponds to an atomic computation step,
such as LLM generation, tool invocation, retrieval, verification, or data
processing, and each edge represents a dependency between steps. Unlike a
static workflow, this reasoning graph may evolve dynamically as intermediate
LLM outputs and tool results determine subsequent computation. Nevertheless,
at any point during execution, portions of the graph whose dependencies are
resolved can be materialized into executable directed acyclic graphs (DAGs).
This representation exposes the dependency structure and available
parallelism of agent execution, providing a foundation for fine-grained
scheduling across heterogeneous resources.

\begin{figure*}[!t]
  \centering
  \includegraphics[width=0.8\linewidth]{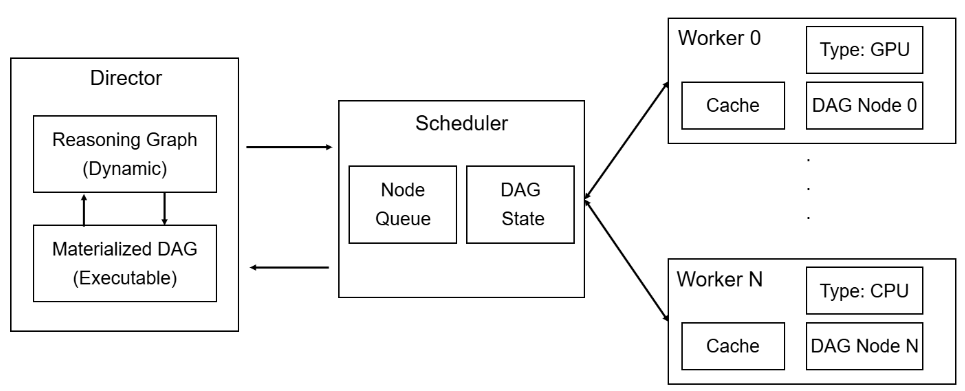}
  \caption{Architecture of \sysname.}
  \label{fig:system_overview}
  \Description{1}
\end{figure*}

Motivated by this observation, we present \textbf{\sysname}, a DAG-centric execution
system for massive agent reasoning workloads. As shown in
Figure~\ref{fig:system_overview}, \sysname decouples agent reasoning from
resource management through three major components. The \textit{Director}
transforms incoming agent tasks into dynamic reasoning graphs and
incrementally materializes executable DAG flows according to intermediate
reasoning states. The \textit{Scheduler} maintains a global view of executable
computation nodes across all active DAGs and dispatches them to heterogeneous
GPU and CPU workers based on their computation requirements. The
\textit{Workers} execute individual computation nodes and exchange intermediate
results through a shared execution layer. By separating reasoning
orchestration, resource scheduling, and hardware execution, \sysname enables
fine-grained resource sharing and scalable parallel execution across
heterogeneous computing resources.

We further develop a theoretical framework to characterize the throughput
benefits of node-level scheduling compared with traditional task-level
scheduling. Our analysis reveals that the achievable improvement is determined
by the alignment between system resource composition and workload composition.
When task-level scheduling binds heterogeneous resources together, abundant
resources can remain idle if their corresponding computation phase is not
active. In contrast, node-level scheduling can dynamically redistribute these
resources across independent computation nodes from different tasks. In the
idealized setting, the throughput improvement can approach the degree of
resource imbalance, revealing when DAG-centric execution provides the largest
benefits.

Our contributions are summarized as follows.

\begin{itemize}

\item \textbf{DAG-centric execution abstraction for massive agent serving.}
We identify resource fragmentation caused by task-level resource ownership as a
fundamental scalability bottleneck in agent serving. We introduce a DAG-centric
execution model that enables fine-grained scheduling of agent reasoning steps
across heterogeneous resources.

\item \textbf{\sysname system architecture.}
We design and implement \sysname, a scalable agent execution system composed
of a Director, Scheduler, and Workers. The system supports dynamic reasoning
graph generation, online DAG refinement, global DAG scheduling, and
heterogeneous GPU/CPU execution.

\item \textbf{Theoretical analysis of node-level scheduling.}
We develop a throughput model that characterizes the advantage of node-level
scheduling over task-level scheduling. The analysis reveals how performance
improvement depends on resource heterogeneity, workload characteristics, and
the available parallelism within reasoning graphs.

\item \textbf{Experimental evaluation.}
We evaluate \sysname using synthetic and realistic agent workloads. The
results demonstrate significant throughput improvements over task-level
scheduling and validate the conditions under which DAG-centric execution
provides substantial gains.

\end{itemize}

\section{System Design}

\sysname introduces a graph-driven execution framework for massive agent
reasoning workloads. Instead of assigning resources to an entire agent task,
\sysname exposes the internal computation structure of agent reasoning and
enables fine-grained execution at the granularity of individual computation
nodes. Each agent task is represented as a dynamic reasoning graph, which is
incrementally materialized into executable DAG flows. These DAG nodes can then
be independently scheduled across a shared pool of heterogeneous workers,
allowing GPU-intensive and CPU-intensive operations from different tasks to
share cluster resources efficiently.

As shown in Figure~\ref{fig:system_overview}, \sysname consists of three
major components: the \emph{Director}, which manages the evolution of reasoning
graphs and generates executable computation plans; the \emph{Scheduler}, which
performs global dependency-aware node scheduling across heterogeneous workers;
and the \emph{Workers}, which execute individual computation nodes and provide
runtime feedback.

\subsection{Director: Dynamic DAG Generation}
The Director serves as the reasoning control plane of \sysname. Unlike a
traditional workflow planner that generates a fixed execution graph before
runtime, the Director manages a dynamically evolving reasoning process, where
future computation steps may depend on intermediate execution results.

Given an incoming agent task, the Director first analyzes the task objective
and constructs an initial reasoning graph. Each node in the reasoning graph
represents an atomic reasoning or computation step, such as LLM inference,
tool invocation, retrieval, verification, or data processing, while edges
represent logical dependencies among these steps. The reasoning graph captures
the semantic structure of how the agent solves a problem, rather than only the
execution order.

To enable distributed execution, the Director incrementally materializes
executable DAG flows from the current reasoning graph. During this process, the
Director identifies executable computation nodes, determines their dependency
constraints, and annotates each node with execution requirements, including
computation type and resource preference. The generated DAG therefore serves as
an execution representation of the current reasoning state, which can be
directly consumed by the Scheduler for distributed execution.

The reasoning graph is continuously updated throughout task execution.
Intermediate results produced by Workers may reveal new information, invalidate
previous assumptions, or introduce additional reasoning requirements. Upon
receiving execution feedback, the Director evolves the reasoning graph by
creating new nodes, refining dependencies, expanding new execution branches, or
terminating unnecessary computation paths. It then incrementally updates the
corresponding executable DAG flows. This dynamic graph evolution enables
\sysname to support open-ended agent reasoning, where the complete execution
plan is not required to be known before execution begins.

In addition to reasoning graph management, the Director maintains the global
context state of each agent task. It manages the lifecycle of intermediate
data generated across different computation nodes, tracks dependencies among
data objects, and provides required context when new reasoning steps are
generated. By maintaining both the evolving reasoning graph and the associated
task context, the Director bridges high-level agent reasoning with low-level
distributed execution.

\subsection{Scheduler: DAG-aware Node Scheduling}
The Scheduler is the execution control plane of \sysname. Its primary responsibility is to map executable DAG nodes to appropriate heterogeneous computing resources. Based on the node types and resource requirements specified by the Director, the Scheduler dispatches each node to a suitable GPU or CPU worker. It continuously monitors resource availability and execution progress, allowing nodes from the same DAG as well as nodes from different DAGs to execute concurrently. In this way, the Scheduler separates the logical reasoning plan from its physical execution and enables \sysname to efficiently utilize a heterogeneous cluster.

The Scheduler also provides elastic fault tolerance for distributed execution. Workers may fail due to hardware failures, resource exhaustion, network errors, or other runtime issues. When a worker failure is detected, the Scheduler identifies the affected nodes and reschedules retryable tasks to other suitable workers without restarting the entire DAG. Since the execution state and intermediate results of completed nodes are preserved, \sysname can recover at the granularity of individual DAG nodes and avoid unnecessary recomputation. This design allows the system to continue making progress despite failures in the underlying worker pool.

In addition, the Scheduler maintains the temporary execution state of active DAGs. This state includes node execution status, assigned workers, intermediate execution results, and other information required to coordinate ongoing computation. The Scheduler continuously communicates this execution state to the Director, allowing the Director to observe intermediate outcomes and provide new instructions when the reasoning plan needs to evolve. For example, the Director may introduce new nodes or modify subsequent execution based on intermediate results. The Scheduler then incorporates these updates into the current execution state and continues scheduling the resulting DAG. Thus, the Scheduler serves as the bridge between the evolving logical reasoning process managed by the Director and the physical execution performed by the Workers.

\subsection{Worker: Heterogeneous Node Execution}

Workers are the execution layer of \sysname. Their primary responsibility is to execute individual DAG nodes dispatched by the Scheduler. Upon receiving a task, a worker obtains the required inputs and execution context, performs the corresponding computation, and produces the node output. Workers are agnostic to the global reasoning process and focus on reliably executing the specific computation assigned to them.

Workers also manage their local computing resources, including GPUs, CPUs, memory, models, and runtime environments. Each worker maintains the state of its available resources and exposes this information to the Scheduler, allowing the Scheduler to make resource-aware placement decisions. For GPU workers, this may include managing model instances, GPU memory, and inference environments; for CPU workers, it may include managing CPU capacity, memory, and execution environments. This local resource management hides hardware-specific details from the higher-level scheduling layer.

Finally, Workers continuously provide execution feedback to the Scheduler. In addition to the output of each DAG node, this feedback includes execution status, resource utilization, execution time, failures, and other runtime information. The Scheduler uses this information to update the current DAG execution state and make subsequent scheduling decisions, while the Director can use relevant execution outcomes to determine whether the reasoning DAG should be further updated. Workers therefore close the execution loop between physical computation, scheduling, and the evolution of agent reasoning.

\section{System Analysis}

\subsection{Theorical Analysis of Scheduling}
\label{subsection:theorical_analysis}
Consider a computing pool with \(N_{\mathrm{GPU}}\) identical GPUs and
\(N_{\mathrm{CPU}}\) identical CPUs. An infinite stream of homogeneous agent tasks
arrives. 
Each task is pre-converted into a DAG of computational nodes. Every node is either a GPU node or a CPU node and has unit execution time.
The total GPU work and total CPU work of one task are denoted by \(\tau_{\mathrm{GPU}}>0\) and \(\tau_{\mathrm{CPU}}>0\), respectively. 
There are no cross-task dependencies, and nodes from different tasks may execute concurrently, provided intra-task dependencies are respected.

\begin{definition}[Task-level parallelism, baseline]
\label{def:task}
The system maintains a queue of tasks. At most
\(K=\min(N_{\mathrm{GPU}},N_{\mathrm{CPU}})\) tasks can be in service
simultaneously. Each admitted task is allocated exactly one GPU and one CPU, and it
holds both resources until completion. Its DAG nodes are scheduled on this fixed
resource pair as soon as their intra-task dependencies allow. 
\end{definition}

\begin{lemma}[Execution time and throughput of task-level parallelism]
\label{lem:task}
Let \(T_{\mathrm{task}}\) be the minimum wall-clock execution time of one task under
Definition~\ref{def:task}. Then
\begin{equation}
\max(\tau_{\mathrm{GPU}},\tau_{\mathrm{CPU}})
\;\le\; T_{\mathrm{task}}
\;\le\; \tau_{\mathrm{GPU}}+\tau_{\mathrm{CPU}}.
\label{eq:Trange}
\end{equation}
Moreover, the steady-state throughput of task-level parallelism is
\begin{equation}
\Theta_{\mathrm{task}} \;=\; \frac{K}{T_{\mathrm{task}}},
\label{eq:TP}
\end{equation}
where \(K=\min(N_{\mathrm{GPU}},N_{\mathrm{CPU}})\).
\end{lemma}

\begin{proof}[Proof of Lemma~\ref{lem:task}]
A task receives exactly one GPU and one CPU. The GPU must spend a total of
\(\tau_{\mathrm{GPU}}\) busy time and the CPU must spend a total of
\(\tau_{\mathrm{CPU}}\) busy time. Even with perfect overlap, the task cannot finish
before both totals have been served, hence before
\(\max(\tau_{\mathrm{GPU}},\tau_{\mathrm{CPU}})\).

Conversely, because there are only two resources and the task is a DAG, at least one
of the two resources can always be busy until the task completes. Indeed, if work
remains, any source node in the remaining DAG has all dependencies satisfied and is
ready to execute on either the GPU or the CPU. Therefore the makespan cannot exceed
the total busy time \(\tau_{\mathrm{GPU}}+\tau_{\mathrm{CPU}}\).

Since \(K\) tasks are in service simultaneously and each completes after
\(T_{\mathrm{task}}\), the departure rate is \(K/T_{\mathrm{task}}\).
\end{proof}

\begin{definition}[Node-level parallelism]
\label{def:node}
All nodes of all tasks are submitted to a global scheduler that can map any GPU node
to any idle GPU and any CPU node to any idle CPU as soon as its intra-task
dependencies are met. There is no restriction that a task must be assigned to a fixed
resource pair, and nodes from different tasks may be interleaved freely.
\end{definition}

\begin{lemma}[Ideal throughput of Node-level parallelism]
\label{lem:node}
Under Definition~\ref{def:node}, zero scheduling overhead, and perfect cross-task
pipelining, the maximal system throughput is
\begin{equation}
\Theta_{\mathrm{node}}
\;=\;
\min\!\left(
\frac{N_{\mathrm{GPU}}}{\tau_{\mathrm{GPU}}},\,
\frac{N_{\mathrm{CPU}}}{\tau_{\mathrm{CPU}}}
\right).
\label{eq:DP}
\end{equation}
\end{lemma}

\begin{proof}[Proof of Lemma~\ref{lem:node}]
Let \(\rho\) denote the steady-state task completion rate. 
Each completed task consumes \(\tau_{\mathrm{GPU}}\) GPU busy time and \(\tau_{\mathrm{CPU}}\) CPU busy time.
Therefore
\[
\rho\,\tau_{\mathrm{GPU}} \le N_{\mathrm{GPU}},
\qquad
\rho\,\tau_{\mathrm{CPU}} \le N_{\mathrm{CPU}}.
\]
Hence
\[
\rho \le \min\!\left(
\frac{N_{\mathrm{GPU}}}{\tau_{\mathrm{GPU}}},\,
\frac{N_{\mathrm{CPU}}}{\tau_{\mathrm{CPU}}}
\right).
\]
Under the ideal assumptions, the bottleneck resource can be kept fully occupied by
interleaving nodes from different tasks, so the upper bound is achievable.
\end{proof}

\begin{theorem}[Throughput improvement factor]
\label{thm:S}
Let
\[
\lambda = \frac{\Theta_{\mathrm{node}}}{\Theta_{\mathrm{task}}}
\]
be the throughput improvement factor of Node-level parallelism over task-level
parallelism. Then
\begin{equation}
\lambda_{\min}\;\le\; \lambda \;\le\; \lambda_{\max},
\label{eq:Srange}
\end{equation}
where
\begin{align}
\lambda_{\min}
&\;=\;
\frac{\max(\tau_{\mathrm{GPU}},\tau_{\mathrm{CPU}})}
     {\min(N_{\mathrm{GPU}},N_{\mathrm{CPU}})}
\,
\min\!\left(
\frac{N_{\mathrm{GPU}}}{\tau_{\mathrm{GPU}}},\,
\frac{N_{\mathrm{CPU}}}{\tau_{\mathrm{CPU}}}
\right),
\label{eq:Smin}\\
\lambda_{\max}
&\;=\;
\frac{\tau_{\mathrm{GPU}}+\tau_{\mathrm{CPU}}}
     {\min(N_{\mathrm{GPU}},N_{\mathrm{CPU}})}
\,
\min\!\left(
\frac{N_{\mathrm{GPU}}}{\tau_{\mathrm{GPU}}},\,
\frac{N_{\mathrm{CPU}}}{\tau_{\mathrm{CPU}}}
\right).
\label{eq:Smax}
\end{align}
\end{theorem}

\begin{proof}
Let
\[
K=\min(N_{\mathrm{GPU}},N_{\mathrm{CPU}}),
\qquad
D=\min\!\left(
\frac{N_{\mathrm{GPU}}}{\tau_{\mathrm{GPU}}},\,
\frac{N_{\mathrm{CPU}}}{\tau_{\mathrm{CPU}}}
\right).
\]
From Lemma~\ref{lem:task} and Lemma~\ref{lem:node},
\[
\lambda
=
\frac{\Theta_{\mathrm{node}}}{\Theta_{\mathrm{task}}}
=
\frac{D}{K/T_{\mathrm{task}}}
=
\frac{T_{\mathrm{task}}}{K}\,D.
\]
By Lemma~\ref{lem:task}, Eq.~\eqref{eq:Trange},
\[
\max(\tau_{\mathrm{GPU}},\tau_{\mathrm{CPU}})
\;\le\; T_{\mathrm{task}}
\;\le\;
\tau_{\mathrm{GPU}}+\tau_{\mathrm{CPU}}.
\]
Because \(K>0\) and \(D>0\), multiplying the latter inequality by \(D/K\)
preserves the ordering:
\[
\frac{\max(\tau_{\mathrm{GPU}},\tau_{\mathrm{CPU}})}{K}\,D
\;\le\;
\frac{T_{\mathrm{task}}}{K}\,D
\;\le\;
\frac{\tau_{\mathrm{GPU}}+\tau_{\mathrm{CPU}}}{K}\,D.
\]
Substituting the definitions of \(K\) and \(D\) yields exactly
\eqref{eq:Smin}--\eqref{eq:Smax}.
\end{proof}

\subsection{Quick Estimation of Throughput Gain}
\label{sec:quick_est}

Recall from Theorem~\ref{thm:S} that the throughput gain of node-level parallelism over task-level parallelism is
\(\lambda \approx D\,T_{\mathrm{task}}/K\). Using the optimistic estimate \(T_{\mathrm{task}}\approx \max(\tau_{\mathrm{GPU}},\tau_{\mathrm{CPU}})\), this expression simplifies to a comparison between the GPU/CPU device imbalance and the GPU/CPU workload imbalance. This gives two practical estimators.

\paragraph{Case 1: Device counts and task workloads are known.}
In this case, substituting the optimistic estimate into \(\lambda \approx D\,T_{\mathrm{task}}/K\) yields:
\[
\lambda
\;\approx\;
\min\left(
\max\left(\frac{N_{\mathrm{GPU}}}{N_{\mathrm{CPU}}},\frac{N_{\mathrm{CPU}}}{N_{\mathrm{GPU}}}\right),
\max\left(\frac{\tau_{\mathrm{GPU}}}{\tau_{\mathrm{CPU}}},\frac{\tau_{\mathrm{CPU}}}{\tau_{\mathrm{GPU}}}\right)
\right).
\]
The gain is limited by whichever imbalance is smaller: a skewed device pool helps only if task workloads are skewed in the same direction.
\emph{Example:} With 1000 GPUs and 100 CPUs, and tasks requiring 100 units of GPU work and 1 unit of CPU work, the device imbalance is 10 and the workload imbalance is 100, so the potential gain is about \(10\times\).

\paragraph{Case 2: Only device counts are known.}
Before deployment, the workload imbalance may be unknown. In this case, the device imbalance alone gives a rough upper-bound estimate:
\[
\lambda
\;\lesssim\;
\frac{\max(N_{\mathrm{GPU}},N_{\mathrm{CPU}})}{\min(N_{\mathrm{GPU}},N_{\mathrm{CPU}})}.
\]
This estimate is meaningful only if future tasks demand the abundant resource proportionally; otherwise the actual gain will be closer to \(1\times\).
\emph{Example:} With 1000 GPUs and 1 CPU, the device imbalance is 1000, so the potential gain can be up to \(1000\times\), provided future tasks are indeed GPU-heavy.

In sum, the key takeaway is that the more the available GPU/CPU resource supply mismatches the GPU/CPU workload demand of agent tasks, the greater the throughput gain of \sysname{} over task-level parallelism; in other words, the degree of imbalance between resource supply and task demand determines how much \sysname{} can potentially improve.

\begin{table*}[!t]
  \centering
  \caption{Task sources, graph structures, and resource composition
  of \benchname-R.}
  \label{tab:adbench-r-overview}
  \begin{tabular}{@{}llrrrrr@{}}
    \toprule
    Dataset & Task Type & Graphs & Nodes & Edges
    & Avg. Depth & GPU/CPU Ratio \\
    \midrule
    StrategyQA & Factual reasoning and Boolean QA
      & 2,061 & 7,642 & 6,090 & 2.67 & 73.6\% / 26.4\% \\
    MuSiQue & Multi-hop evidence reasoning
      & 19,938 & 95,044 & 85,668 & 4.25 & 57.3\% / 42.7\% \\
    ToolBench & Tool selection and invocation
      & 26,999 & 124,408 & 131,936 & 3.20 & 41.1\% / 58.9\% \\
    ALFWorld & Embodied planning and interaction
      & 6,374 & 76,455 & 79,065 & 10.69 & 44.4\% / 55.6\% \\
    \midrule
    Total & Four public task sources
      & 55,372 & 303,549 & 302,759 & 4.42 & 47.8\% / 52.2\% \\
    \bottomrule
  \end{tabular}
\end{table*}

\section{\benchname: Agent Reasoning Graph Benchmark}
\label{sec:benchmark}

We introduce \textbf{\benchname} (Agent Reasoning Graph Benchmark) to standardize agent reasoning workloads and evaluate large-scale agent reasoning systems. \benchname represents each task as a directed graph, where vertices denote atomic operations, such as LLM inference and tool invocation, and edges encode dependencies. Each node specifies its resource type (GPU or CPU), memory requirements, and execution latency. \benchname comprises two subsets: \textbf{\benchname-R}, derived from public task datasets, and \textbf{\benchname-S}, generated synthetically using a parameterized generator.

\subsection{\benchname-R: Public Task-Derived Dataset}

\benchname-R is derived from four public agent reasoning task datasets: StrategyQA~\cite{geva_strategyqa_2021}, MuSiQue~\cite{trivedi_musique_2022}, ToolBench/ToolLLM~\cite{qin_toolllm_2023}, and ALFWorld~\cite{shridhar_alfworld_2021}, covering factual reasoning, multi-hop evidence reasoning, tool use, and embodied interaction, respectively. Table~\ref{tab:adbench-r-overview} summarizes their graph statistics and resource compositions. This benchmark is constructed in three steps.

First, we extract task-specific information from each dataset, including questions and supporting facts from StrategyQA, questions and evidence passages from MuSiQue, task descriptions, available tools, and invocation traces from ToolBench, and goals, environment descriptions, and action sequences from ALFWorld.

Second, we provide the extracted information to \texttt{deepseek-v4-flash} and prompt it to construct a DAG representing each task's reasoning and execution dependencies. Subtasks become operation nodes, and directed edges encode prerequisite relationships. LLM-intensive operations, such as reasoning, planning, and answer generation, are assigned to GPU resources, while tool invocations, environment interactions, and deterministic processing are assigned to CPU resources.

Finally, we normalize the generated graphs into a unified JSON format. Each graph records its source dataset, each node contains an identifier, execution prompt, and resource label, and each edge specifies its source and destination nodes. This representation enables consistent workload processing and scheduling across different task domains.

\subsection{\benchname-S: Parameterized Synthetic Dataset}

\benchname-S uses a parameterized generator to produce reproducible DAG workloads with configurable graph structures, resource requirements, and task concurrency. It shares the graph representation and JSON schema of \benchname-R, enabling controlled evaluation of scheduling behavior under diverse workload conditions.

The generator varies the number of layers, layer widths, and connectivity parameters to produce DAGs with different sizes, dependency patterns, and degrees of parallelism. With uniform node execution times, these workloads isolate the effects of graph topology and dependency constraints, revealing how effectively schedulers exploit intra-task parallelism.

The generator supports CPU and GPU nodes with configurable proportions. Since each node can execute only on a compatible resource, resource contention may delay ready nodes even when their execution times are identical. These workloads evaluate how schedulers coordinate dependency readiness with resource availability and how resource composition affects scheduling performance.

The generator also produces batches of independent DAGs that share a common pool of CPU and GPU resources. Varying the number of concurrent DAGs controls inter-task contention and the number of competing ready nodes. The scheduler must allocate limited heterogeneous resources across tasks while respecting their dependency constraints. These workloads evaluate inter-task resource allocation and scheduling performance as concurrency increases, reflecting scenarios in which multiple agent reasoning tasks execute simultaneously.

\section{Experimental Evaluation}
We evaluate \sysname on real-world and synthetic workloads, focusing on throughput, device utilization, and tail latency under mixed-priority workloads.

\begin{figure*}[t]
  \centering
  \includegraphics[width=\textwidth]{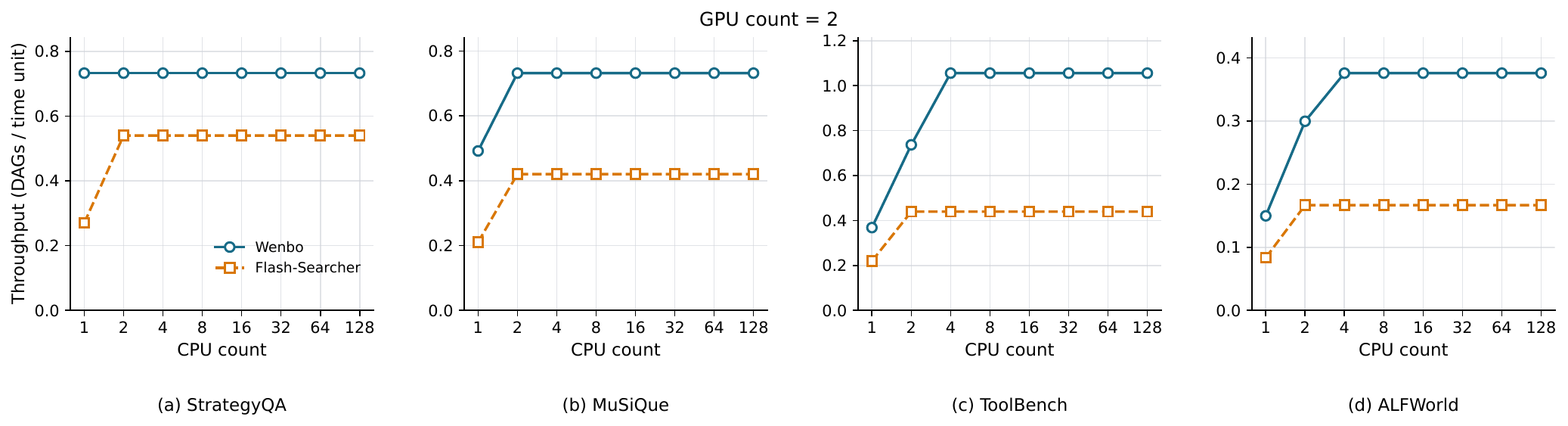}
  \caption{Average throughput on the \benchname-R benchmark, with the number of GPU slots fixed at 2.}
  \label{fig:real-fixed-gpu-scaling}
\end{figure*}

\begin{figure*}[t]
  \centering
  \includegraphics[width=\textwidth]{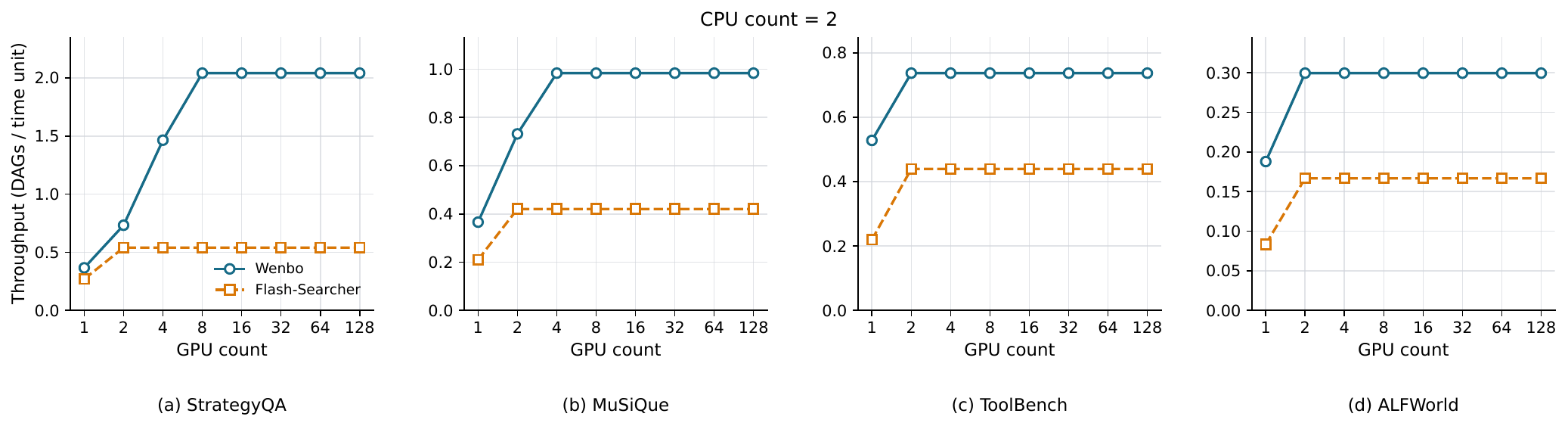}
  \caption{Average throughput on the \benchname-R benchmark, with the number of CPU slots fixed at 2.}
  \label{fig:real-fixed-cpu-scaling}
  \label{fig:real-device-scaling}
\end{figure*}

\subsection{Experimental Setup}

\subsubsection*{\textbf{Workload Configuration}}
All experiments use the datasets introduced in \benchname. For simplicity, we assign every node an execution cost of one time unit, regardless of device type, and ignore communication and other overheads. Within each comparison, all methods process the same complete dataset in the same task order and run until all inference tasks finish.

\subsubsection*{\textbf{Baselines}}
We compare methods that support DAG-based reasoning workflows. Flash-Searcher~\cite{qin2026flash} is a state-of-the-art approach to DAG-based agent reasoning, originally designed for single-task execution. We adapt it for parallel workloads by statically assigning one GPU and one CPU to each reasoning task and reserving both resources for the lifetime of its DAG.

\subsection{Evaluation on \benchname-R}
\label{sec:real-results}

\subsubsection{\textbf{Throughput Scaling}}
Figures~\ref{fig:real-fixed-gpu-scaling} and~\ref{fig:real-fixed-cpu-scaling} show throughput as the numbers of CPUs and GPUs vary, respectively, while the other device type is fixed. We can find the following three key observations.

First, \sysname achieves $2\times$--$4\times$ higher throughput than Flash-Searcher across all four datasets under identical resource configurations. The reason is that: by scheduling ready nodes across DAGs, \sysname dynamically shares resources, whereas Flash-Searcher reserves them even when tasks await dependencies.
Second, adding resources of only one device type barely improves Flash-Searcher's throughput, whereas \sysname benefits from additional resources in most configurations. 
This further shows  that by decoupling resource allocation from task lifetime, \sysname exposes more of the available node-level parallelism.
Third, \sysname's throughput gains eventually plateau as additional resources shift the bottleneck to the other device type. 
This is because that the maximum gain from node-level over task-level parallelism is bounded by the smaller of the resource imbalance ratio and workload imbalance ratio. This behavior is consistent with the resource-capacity constraints established in our theoretical analysis.

\begin{table*}[!t]
  \centering
  \caption{GPU idle rates (\%) on \benchname-R with the number of GPUs fixed at 2.}
  \label{tab:real-gpu-idle}
  \small
  \setlength{\tabcolsep}{4pt}
  \renewcommand{\arraystretch}{1.08}
  \resizebox{\textwidth}{!}{%
  \begin{tabular}{@{}c*{12}{r}@{}}
    \toprule
    \multirow[c]{2}{*}{\#CPUs}
      & \multicolumn{3}{c}{StrategyQA}
      & \multicolumn{3}{c}{MuSiQue}
      & \multicolumn{3}{c}{ToolBench}
      & \multicolumn{3}{c}{ALFWorld} \\
    \cmidrule(lr){2-4}\cmidrule(lr){5-7}
    \cmidrule(lr){8-10}\cmidrule(lr){11-13}
      & \multicolumn{1}{c}{Flash-Searcher}
      & \multicolumn{1}{c}{\sysname}
      & \multicolumn{1}{c}{Imp.$\uparrow$}
      & \multicolumn{1}{c}{Flash-Searcher}
      & \multicolumn{1}{c}{\sysname}
      & \multicolumn{1}{c}{Imp.$\uparrow$}
      & \multicolumn{1}{c}{Flash-Searcher}
      & \multicolumn{1}{c}{\sysname}
      & \multicolumn{1}{c}{Imp.$\uparrow$}
      & \multicolumn{1}{c}{Flash-Searcher}
      & \multicolumn{1}{c}{\sysname}
      & \multicolumn{1}{c}{Imp.$\uparrow$} \\
    \midrule
      1 & 63.167 & 0.060 & 99.90
        & 71.276 & 32.800 & 53.98
        & 79.197 & 65.106 & 17.79
        & 77.820 & 60.153 & 22.70 \\
      2 & 26.350 & 0.060 & 99.77
        & 42.553 & 0.006 & 99.99
        & 58.396 & 30.215 & 48.26
        & 55.644 & 20.316 & 63.49 \\
      4 & 26.350 & 0.060 & 99.77
        & 42.553 & 0.006 & 99.99
        & 58.396 & 0.006 & 99.99
        & 55.644 & 0.042 & 99.92 \\
      8 & 26.350 & 0.060 & 99.77
        & 42.553 & 0.006 & 99.99
        & 58.396 & 0.006 & 99.99
        & 55.644 & 0.041 & 99.93 \\
     16 & 26.350 & 0.060 & 99.77
        & 42.553 & 0.006 & 99.99
        & 58.396 & 0.006 & 99.99
        & 55.644 & 0.041 & 99.93 \\
     32 & 26.350 & 0.060 & 99.77
        & 42.553 & 0.006 & 99.99
        & 58.396 & 0.006 & 99.99
        & 55.644 & 0.041 & 99.93 \\
     64 & 26.350 & 0.060 & 99.77
        & 42.553 & 0.006 & 99.99
        & 58.396 & 0.006 & 99.99
        & 55.644 & 0.041 & 99.93 \\
    128 & 26.350 & 0.060 & 99.77
        & 42.553 & 0.006 & 99.99
        & 58.396 & 0.006 & 99.99
        & 55.644 & 0.041 & 99.93 \\
    \bottomrule
  \end{tabular}%
  }
\end{table*}

\subsubsection{\textbf{Device Utilization}}
Table~\ref{tab:real-gpu-idle} reports GPU idle rates with the number of GPUs fixed at two while varying the number of CPUs.\footnote{The CPU-scarce scenario can be obtained by swapping the two device types, yielding similar conclusions. Due to space constraints, we focus on the GPU-scarce scenario in the remaining experiments.}
We can clearly see that \sysname substantially reduces GPU idle rates across all datasets and configurations. Unlike Flash-Searcher, which reserves GPUs throughout DAG execution, \sysname releases devices immediately after node completion, allowing other ready nodes to use them while their original DAGs await dependencies.
In addition, we also find that the impact of CPU scaling on \sysname's GPU utilization varies across datasets, reflecting differences in CPU workload demands.. On StrategyQA and MuSiQue, GPU idle rates remain nearly unchanged, as GPUs are already highly utilized. In contrast, ToolBench and ALFWorld have heavier CPU workloads, so additional CPU resources accelerate CPU-bound nodes and expose subsequent GPU-bound nodes earlier. These results highlight how dependency-aware node-level scheduling improves GPU utilization by coordinating heterogeneous resources.

\begin{figure*}[t]
  \centering
  \includegraphics[width=\textwidth]{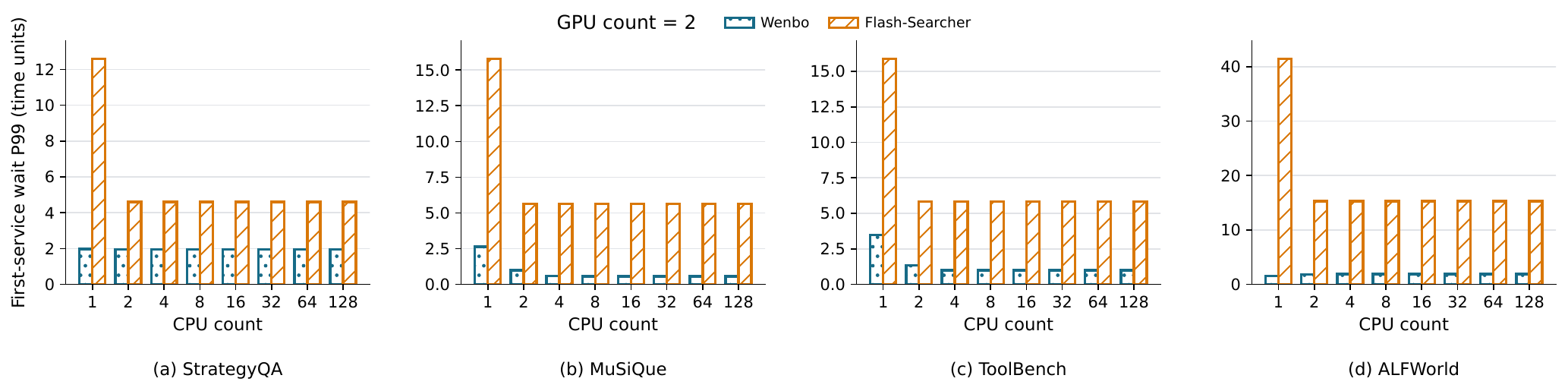}
  \caption{P99 first-service waiting time on \benchname-R as the number of CPUs varies, with the number of GPUs fixed at 2.}
  \label{fig:real-priority-latency-wide}
\end{figure*}

\begin{table}[t]
  \centering
  \caption{P99 foreground response time (units) in the same-source mixed-workload experiment on \benchname-R, with 2 GPUs, 8 CPUs, and 16 outstanding background requests maintained throughout.}
  \small
  \label{tab:real-priority-tail2}
  \begin{tabular}{@{}lrrr@{}}
    \toprule
    \multirow[c]{2}{*}{Dataset} & \multicolumn{2}{c}{Foreground P99 Response Time} & \multirow[c]{2}{*}{Speedup$\uparrow$} \\
    \cmidrule(lr){2-3}
    & Flash-Searcher & \sysname & \\
    \midrule
StrategyQA & 8.892 & 5.911 & 1.50$\times$ \\
MuSiQue & 10.881 & 7.035 & 1.55$\times$ \\
ToolBench & 11.458 & 7.251 & 1.58$\times$ \\
ALFWorld & 29.631 & 18.837 & 1.57$\times$ \\
    \bottomrule
  \end{tabular}
\end{table}

\subsubsection{\textbf{Priority Scheduling under Mixed Workloads}}
\label{sec:real-priority-service}
Following~\cite{gujarati_clockwork_2020}, we evaluate foreground latency under Poisson arrivals using two metrics: P99 first-service waiting time (from arrival to first-node execution) and P99 end-to-end response time (from arrival to DAG completion). We maintain 16 outstanding background requests, replenishing each upon completion. Foreground and background requests are sampled uniformly with replacement from the same workload-specific DAG set, differing only in priority. Foreground arrivals follow a Poisson process at 20\% of batch-average throughput. After warming up with 1,000 foreground requests, we measure the next 10,000 and wait for all to complete.

As shown in Figure~\ref{fig:real-priority-latency-wide}, \sysname substantially reduces P99 first-service waiting time across all workloads, achieving 22$\times$--99$\times$ lower waiting times than the baseline.  
We also find that the magnitude of the improvement varies across datasets, reflecting differences in their task-level device-demand distributions and, consequently, in the devices required by the DAG nodes selected for first service. 
Table~\ref{tab:real-priority-tail2} further shows that \sysname reduces P99 end-to-end response time by an average of $1.55\times$ across all four datasets. The smaller gains suggest that subsequent execution and dependency constraints continue to contribute to tail latency. Overall, \sysname improves both foreground responsiveness and end-to-end tail performance under mixed-priority workloads.

\subsection{Evaluation on \benchname-S}
We use a synthetic benchmark to isolate the effects of task count, DAG complexity, node-type distribution, and device configuration.

\begin{figure}[t]
  \centering
  \includegraphics[width=0.5\textwidth]{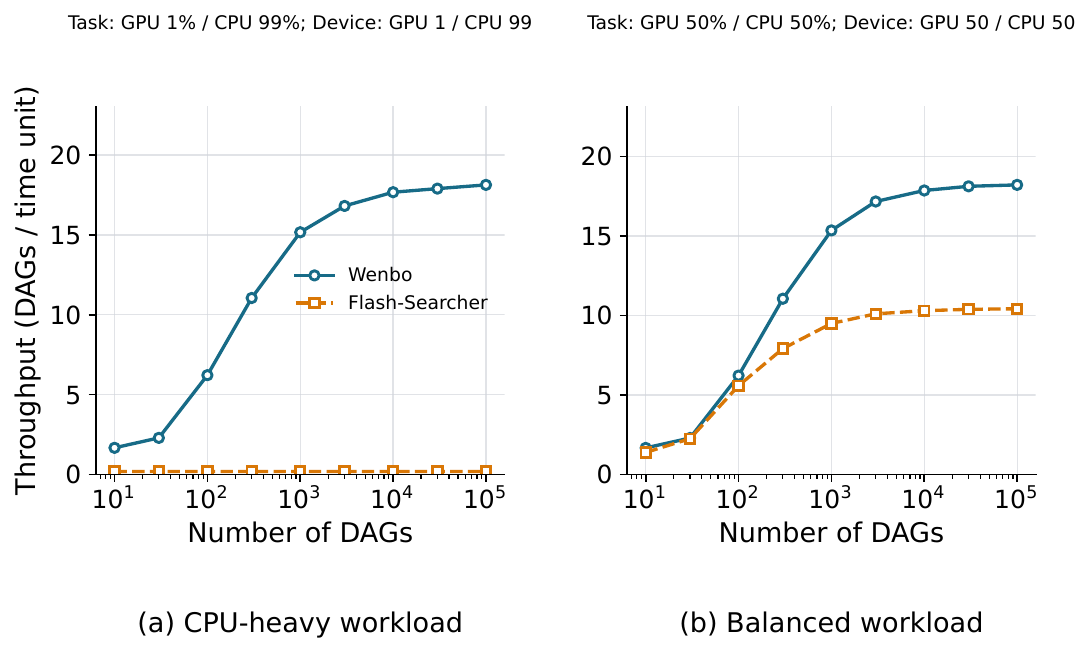}
  \caption{Throughput as the DAG number varies on \benchname-S.}
  \label{fig:synthetic-count-scaling}
\end{figure}

\subsubsection{\textbf{Scaling with Task Number}}
We generate synthetic DAGs that match the structural distributions of the real-world \benchname-R datasets, with $5.48 \pm 2.73$ nodes and a depth of $4.42 \pm 2.58$. We evaluate two workload configurations. The CPU-heavy workload assigns GPU and CPU node probabilities of 1\% and 99\%, respectively, with one GPU and 99 CPUs. The balanced workload uses equal node-type probabilities and 50 GPUs and 50 CPUs.

As shown in Figure~\ref{fig:synthetic-count-scaling}(a), under the CPU-heavy workload, the throughput speedup of \sysname over Flash-Searcher increases from $9\times$ to $99\times$ as the number of DAGs grows, eventually approaching the capacity gap implied by the resource ratio.
On the other hand, as shown in Figure~\ref{fig:synthetic-count-scaling}b), \sysname shows a smaller but consistent throughput advantage for \sysname under the balanced workload, with speedups increasing from $1.1\times$ to $1.75\times$. The reason is that the task node-type distribution better matches device availability, reducing resource waste caused by task-level resource pairing. 
Overall, both results align with our theoretical analysis: the maximum speedup of node-level over task-level parallelism is bounded by the smaller of the resource imbalance ratio and the workload imbalance ratio.

\begin{figure}[t]
  \centering
  \includegraphics[width=0.5\textwidth]{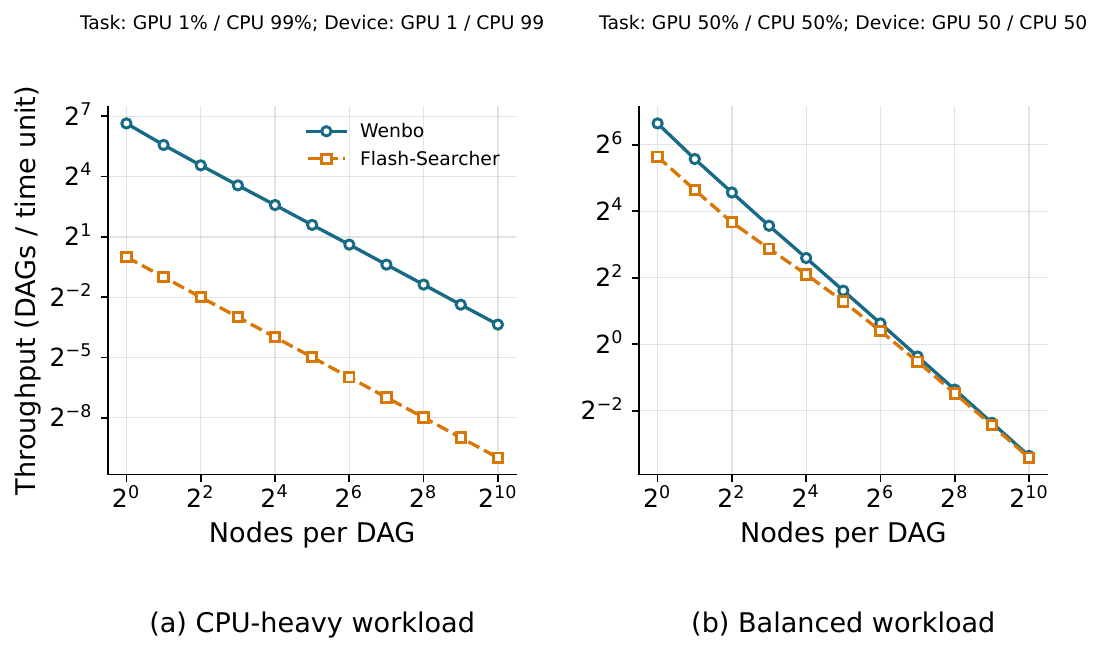}
  \caption{Throughput as the DAG size varies on \benchname-S.}
  \label{fig:synthetic-node-complexity}
\end{figure}

\subsubsection{\textbf{Impact of DAG Size}}
To evaluate the impact of task complexity, we fix the number of inference tasks at 1,000 and vary the number of nodes per DAG, while keeping the workload distributions and device configurations unchanged from the previous experiment.

As shown in Figure~\ref{fig:synthetic-node-complexity}, although throughput decreases for both methods as DAG size increases, \sysname maintains an approximately $99\times$ throughput advantage over Flash-Searcher. This result is consistent with our theoretical analysis of the upper bound on the speedup of node-level over task-level parallelism.
However, we also notice that under the balanced workload (Figure~\ref{fig:synthetic-node-complexity}b)), the performance advantage of \sysname is less pronounced and diminishes as DAGs grow. This is because balanced tasks and devices leave less room for improvement through node-level parallelism. Moreover, larger DAGs expose more executable nodes, allowing Flash-searcher to saturate the available devices and thereby reducing the marginal benefit of \sysname's scheduling strategy.

\section{Related Work}
\sysname lies at the intersection of four three lines: agent reasoning
systems, DAG-based LLM reasoning, and heterogeneous resource scheduling.
Existing approaches address these aspects largely in isolation, leaving
open the challenge of efficiently executing large numbers of concurrent
agent workflows with dynamic dependencies and heterogeneous CPU/GPU
requirements.

\subsection{Agent Reasoning Systems}
Frameworks such as LangChain, AutoGen, and BabyAGI support agent
composition, multi-agent interaction, and LLM-driven task planning
~\cite{chase2022langchain, wu2023autogen, nakajima2023babyagi}.
However, these frameworks primarily focus on orchestration and functionality,
rather than efficient resource utilization at scale.
Distributed execution frameworks such as Ray and agent-serving systems
such as AgentServe provide infrastructure for parallel task execution
~\cite{moritz2018ray}. However, coarse-grained
task-level resource allocation can cause resource fragmentation because
agent workflows interleave GPU-intensive LLM inference with CPU-intensive
operations such as tool execution and memory retrieval. GPUs may remain
idle during CPU-bound phases, while CPU capacity is underutilized during
GPU-bound phases. Techniques such as continuous batching and
prefill--decode disaggregation improve LLM serving efficiency, but do not
by themselves address resource fragmentation across an entire agent workflow
~\cite{kwon2023efficient, agrawal2023sarathi}. In contrast, Wenbo decomposes
agent workflows into fine-grained DAG nodes and schedules ready operations
across a shared CPU/GPU worker pool.

\subsection{DAG-based LLM Reasoning}

Tree of Thoughts explores alternative reasoning paths through tree-based
search, while Graph of Thoughts generalizes reasoning to graph structures
that support more flexible composition of intermediate states
~\cite{yao2023tree, besta2024graph}. These approaches focus on improving
reasoning quality rather than scheduling execution across concurrent
workflows.
DAGs are also used in LLM serving and distributed model execution.
Sarathi-Serve investigates scheduling strategies for LLM inference,
while Alpa decomposes model computation to exploit parallelism across
devices~\cite{agrawal2023sarathi, zheng2022alpa}. Unlike these systems,
which primarily target model execution or serving pipelines, agent
execution DAGs combine heterogeneous operations whose dependencies may
evolve at runtime. Their nodes vary in granularity and resource demand,
requiring coordination across both CPU and GPU workers. Wenbo addresses
these challenges by dynamically scheduling ready nodes across concurrent
agent workflows.

\subsection{Heterogeneous Resource Scheduling}

Prior work has extensively studied resource allocation in cluster computing
and deep learning. TetriSched uses mixed-integer linear programming to
schedule jobs with diverse resource requirements, Gandiva improves GPU
utilization through time-slicing and migration, and Optimus dynamically
adjusts resource allocation based on predicted job performance
~\cite{tumanov2016tetrisched, xiao2018gandiva, peng2018optimus}.
These systems primarily schedule jobs or training tasks, rather than
fine-grained operations from dynamically evolving agent workflows.
Model-parallel systems such as Alpa operate at a finer granularity by
decomposing model computation into operators and mapping them across
devices~\cite{zheng2022alpa}. However, existing methods mainly focus on parallelizing
model execution rather than coordinating heterogeneous operations across
many independent workflows. Wenbo combines fine-grained execution with
cross-workflow scheduling: a global scheduler dispatches dependency-ready
nodes to appropriate CPU or GPU workers, exploiting parallelism both
within and across agent trajectories.

In summary, Wenbo combines DAG-based execution with fine-grained,
cross-workflow CPU/GPU scheduling for dynamically evolving agent
workloads. Its focus is to improve aggregate throughput by exploiting
parallelism across both operations within a workflow and independent
agent trajectories.

\section{Conclusion}
We presented \textbf{\sysname}, a DAG-centric execution system for scaling LLM-based agent reasoning. \sysname decouples reasoning orchestration from resource management by incrementally materializing dynamic reasoning graphs into executable DAGs and scheduling individual computation steps across heterogeneous GPU and CPU resources. We further developed a theoretical framework to characterize the throughput benefits of DAG-level scheduling and evaluated the system on synthetic and realistic agent workloads, demonstrating significant improvements over task-level scheduling. Our work highlights DAG-centric execution as a promising approach to reducing resource fragmentation and improving the scalability of large-scale agent services.

\bibliographystyle{ACM-Reference-Format}
\bibliography{sample}

\end{document}